\documentclass[twocolumn,superscriptaddress]{revtex4-2}

\usepackage{graphicx}
\usepackage[english]{babel}
\usepackage{amsmath,bbm}
\usepackage{amssymb}
\usepackage{xcolor}
\usepackage{ragged2e}
\usepackage[T2A]{fontenc}
\usepackage[utf8]{inputenc}
\usepackage{bbold}
\newcommand{\ket}[1]{\left|#1\right\rangle}

\begin{document}

\title{Quantum key distribution using high-dimensional photonic entanglement in the presence of broadband noise}

\author{Vera Uzunova}

\affiliation{Centre for Quantum Optical Technologies, Centre of New Technologies, University of Warsaw, Banacha 2c, 02-097 Warsaw, Poland}
\affiliation{Faculty of Physics, University of Warsaw, Pasteura 5, 02-093 Warsaw, Poland}
\affiliation{ Institute of Physics of the National Academy of Sciences of Ukraine, 46 Nauky Ave., 03039 Kyiv, Ukraine}

\author{Konrad Banaszek}

\affiliation{Centre for Quantum Optical Technologies, Centre of New Technologies, University of Warsaw, Banacha 2c, 02-097 Warsaw, Poland}
\affiliation{Faculty of Physics, University of Warsaw, Pasteura 5, 02-093 Warsaw, Poland}

\author{Marcin Jarzyna}

\affiliation{Centre for Quantum Optical Technologies, Centre of New Technologies, University of Warsaw, Banacha 2c, 02-097 Warsaw, Poland}

\email{m.jarzyna@cent.uw.edu.pl}


\begin{abstract}\justifying
We investigate the information-theoretic limits on the efficiency of entanglement-based quantum key distribution (QKD) protocols employing high-dimensional encoding under realistic noise conditions. Operating in $d$-dimensional (qudit) Hilbert spaces, such protocols enable the extraction of multiple secret key bits from individual photon-pair detection events. This approach is particularly relevant in the photon-starved communication regime, typical to satellite communication, where the performance is limited by the received photon flux and the inherently present background radiation generates uncorrelated detection events. By optimizing the photon key efficiency (PKE), defined as the amount of secret key distributed per one detected signal photon pair, we show that in the presence of broadband background noise one can identify an optimal qudit dimension for the QKD protocol as well as an optimal brightness of sources of entangled photon pairs. An approximate analytical expression for the optimized PKE is derived.
\end{abstract}
\maketitle

\section{Introduction}
Security of information remains a key issue in an almost boundless range of applications, spanning from critical infrastructure, through healthcare systems to financial services \cite{Aquina2025a, ml_crypto_iot_healthcare_2024, liu2025cryptography_medical_privacy}. In that sense, cryptography plays a central role in today's communication networks as it ensures that sensitive information transmitted over insecure channels remains accessible only to authorized parties. However, conventional classical cryptographic techniques rely on public-key cryptography schemes \cite{diffie1976new} which are often not secure under attacks employing quantum computers, with RSA being a prominent example \cite{RSA, Shor1994}. Novel post-quantum cryptography classical public key protocols resistant to this threat are being developed \cite{Joseph2022,Bavdekar2023}.

On the other hand, quantum key distribution (QKD) offers a fundamentally different approach to cryptography by exploiting the laws of quantum mechanics to guarantee the security. In particular, the entanglement-based QKD utilizes entanglement which constitutes a fundamental quantum resource 
\cite{EkertPRL1991}. Entanglement-based protocols enable long-distance key distribution and are particularly attractive for satellite quantum networks \cite{YinNAT2020} since they eliminate the requirement for the satellite to be a trusted network node. However, practical implementations of entanglement-based QKD face significant challenges. In particular, entangled photon sources, such as those based on spontaneous parametric down-conversion, are typically characterized by low brightness \cite{kwiat1995high_intensity_entangled,TorresProgOpt2011}, which together with transmission losses makes the signals very weak in terms of the received photon flux. In such a regime, every photon pair is a precious resource from which one would like to extract as many secret key bits as possible.

A way to increase the amount of quantum information carried by a single photon is to use high-dimensional encoding (HDE),  exploiting available degrees of freedom of individual photons such as the transverse wave vector, orbital angular momentum, and/or spectral-temporal modes. High-dimensional entanglement occurs in a wealth of scenarios in atomic and optical physics \cite{LawPRL2000,LawPRA2003,Law2004,FedorovPRA2005}, which offers multiple opportunities for foundational studies as well as paves the way towards practical utilisation. From the application perspective, in contrast to conventional simple two-level encoding using e.g.\ polarization, HDE increases the information capacity per photon \cite{Mower2013, Zhong2015, Jachura2021} and improves robustness against noise and channel loss \cite{Ecker2019, Cozzolino2019, UzunovaIEEEAccess2026}.
Moreover, while increasing the brightness of entangled photon pair sources remains a challenge, many configurations offer high-dimensional entanglement, e.g.\ in time-frequency variables, without additional overheads \cite{URenQIC2003}. 
One can expect that the behavior of HDE quantum communication should be similar to classical communication operating in the photon-starved regime \cite{hemmati2006deep,JarzynaOpticalIngenering,IvanovDSOC2025}, where performance is limited by the number of received photons rather than bandwidth, and the appropriate figure of merit is the photon information efficiency (PIE) \cite{WangWornellIEEETIT2014,JarzynaOpEx2015,BanaszekJLT2020}. Motivated by this analogy, the performance of QKD systems limited by the received photon flux should be characterized using similar efficiency-based measures rather than solely relying on conventional key rates.

In this paper, we investigate the information-theoretical limitations of QKD efficiency for HDE under realistic conditions in the photon-starved regime. The paper is organized as follows. In Sec.~\ref{sec:intro}, we introduce the model of satellite-based entanglement-assisted quantum key distribution and describe the underlying communication scenario. In Sec.~\ref{sec:analytical}, we derive an analytical approximation for the photon key efficiency (PKE) and identify the corresponding optimal operating parameters. Sec.~\ref{sec:results} presents the advantages of high-dimensional encoding under realistic conditions. Finally, Sec.~\ref{sec:conclusions} summarizes the results.

\section{Entanglement based QKD in the photon starved regime}\label{sec:intro}

\begin{figure}[t]
  \includegraphics[width=1\columnwidth]{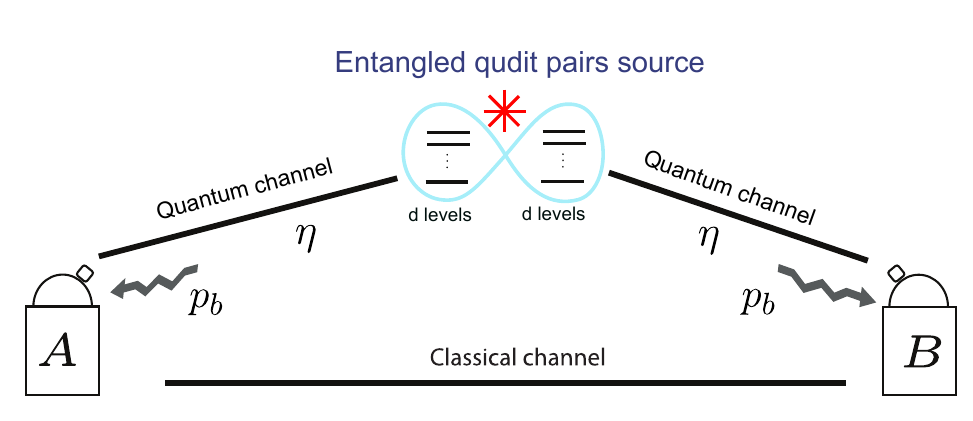}
    \caption{Scheme of entanglement based high dimensional QKD. An entangled qudit source emits two $d$-level qudits in a maximally entangled state, who are ten transmitted to Alice (A) and Bob (B) through a quantum channel with transmittance $\eta$ and background noise photon detection probability $p_b$.}\label{fig:scheme}
\end{figure}

Consider an entanglement-based QKD model, schematically presented in Fig.~\ref{fig:scheme}, in which pairs of qudit-carrying photons are emitted in a time interval of duration $T$ by a source in a pure maximally entangled state
\begin{equation}\label{eq:max_ent}
    \ket{\Psi_d}=\frac{1}{\sqrt{d}}\sum_{i=0}^{d-1}\ket{i}_A\otimes\ket{i}_B,
\end{equation}
with probability $p_{\text{pair}}$ and are distributed to two parties, Alice and Bob, each photon through a lossy and noisy channel characterized by the transmittance $\eta$ and a noise contribution expressed in terms of the probability $p_b$ of detecting a background photon. Crucially, each photon is itself a $d$-dimensional system, which may be realized e.g.\ by creating superpositions over multiple temporal optical modes. The quantum state shared by Alice and Bob, after propagation through the channel, can be expressed  as a Werner state \cite{Werner1989}, i.e. a mixture of an ideal maximally entangled state defined in Eq.~(\ref{eq:max_ent}) and a maximally mixed state
\begin{equation}\label{eq:werner}
\rho_W(w) = w\,|\Psi_d\rangle \langle \Psi_d| + (1-w)\, \frac{\mathbb{1}_{d^2}}{d^2},
\end{equation}
where $w\in [0,1]$.

The parameter $w$ in Eq.~(\ref{eq:werner}) can be expressed in terms of the probability of observing a  coincidence generated by a signal photon pair $P_{\textrm{sig}}$, and an accidental coincidence probability $P_{\textrm{acc}}$ as $w=P_{\textrm{sig}}/P_{\textrm{event}}$, where $P_{\textrm{event}}=P_{\textrm{sig}}+P_{\textrm{acc}}$ is the total probability of observing coinciding detection events by Alice and Bob in their respective detectors in the time interval of duration $T$. The latter probability is given by
\begin{equation}\label{eq:p_event}
P_\text{event} =
\eta^2 p_{\text{pair}}
+ p_b^2
+ 2 \eta p_{\text{pair}} p_b+ \frac{\eta^2 p_{\text{pair}}^2}{2},
\end{equation}
and is composed of terms corresponding to a successful detection of photons from a single entangled pair, occurring with probability $\eta^2 p_{\text{pair}}$,  simultaneous detection of two background noise photons, with a probability $p_b^2$ and mixed events where one detector registers a signal photon while the other registers a noise count, occurring with a probability $2 \eta p_{\text{pair}} p_b$. The last term represents possible coincidences arising from double-pair emissions within the same time interval, which occurs with probability $\eta^2 p_{\text{pair}}^2 / 2$ in the strongly multimode scenario \cite{WasilewskiPRA2008}. The probabilities of signal and accidental coincidences are therefore equal to
\begin{equation}\label{eq:p_corr}
P_\text{sig}  = 
\eta^2 p_{\text{pair}}
+ \frac{\eta^2 p_{\text{pair}}^2}{4}
\end{equation}
and
\begin{equation}\label{eq:p_wrong}
P_\text{acc}  = 
p_b^2
+ 2 \eta p_{\text{pair}} p_b + \frac{\eta^2 p_{\text{pair}}^2}{4},
\end{equation}
respectively. Note that the double-pair emissions contribute equally to both probabilities. This is because Alice and Bob can either observe a coincidence of photons from the same pair, which contributes to Eq.~(\ref{eq:p_corr}), or two different pairs, which introduces the last term in Eq.~(\ref{eq:p_wrong}). Using Eq.~(\ref{eq:p_event}) and Eq.~(\ref{eq:p_corr}) one can express the Werner parameter $w$ as 
\begin{equation}
w
= \frac{\eta^2 p_{\text{pair}}
+ {\eta^2 p_{\text{pair}}^2}/{4}}{\eta^2 p_{\text{pair}}
+ {\eta^2 p_{\text{pair}}^2}/{2}
+ p_b^2
+ 2 \eta p_{\text{pair}} p_b}.
\end{equation}

We assume that Alice and Bob use a $d$-dimensional qudit version of the BBM92 protocol \cite{SheridanScarani2010} in which they perform  measurements in randomly chosen mutually unbiased bases.  While a full set of mutually unbiased bases in dimension $d$ can contain up to $d+1$ bases when $d$ is a prime power \cite{Wooters1989}, practical QKD schemes typically utilize just two bases to simplify implementation and therefore we will consider only this case in the following. We also assume an asymmetric protocol in which only one of the bases is used for key generation and the second one is chosen with only negligible probability to ensure the security. Similarly to the standard qubit QKD, if Alice and Bob choose the same bases, their results are correlated. Measurements in the different bases yield completely random outcomes with corresponding probabilities equal to $1/d$. Decreasing probability of a random coincidence with $d$ increases the protocol security.

The asymptotic secret key rate for a $d$-dimensional protocol is given by \cite{SheridanScarani2010}
\begin{equation}\label{eq:key}
R_{\text{key}} = P_{\text{event}} [\log_2 d - 2H_d(Q)],
\end{equation}
where $P_{\textrm{event}}$ is the probability of observing a coincidence detection event in the same time slot of duration $T$ by Alice and Bob, $H_d(Q)$ denotes the $d$-ary Shannon entropy equal to
\begin{equation}\label{Hd}
H_d(Q)=-(1-Q)\log_2(1-Q)-Q\log_2\left(\frac{Q}{d-1}\right),
\end{equation}
and $Q$ is the quantum bit error rate (QBER) under the assumption that errors are uniformly distributed among the $d-1$ incorrect outcomes. For the Werner state given in Eq.~(\ref{eq:werner}), QBER value reads
\begin{equation}\label{eq:Q}
Q = \frac{d-1}{d}\,(1 - w).
\end{equation}
Note that the high-dimensional encoding operating in a $d$-dimensional Hilbert space allows each detection event to bring up to $\log_2 d$ bits of information, which is reflected by the first term in Eq.~(\ref{eq:key}).

In practice, however, the noise contribution often scales linearly with the qudit dimension $d$, i.e. $p_b=n_b d$, where $n_b$ is the mean number of background photons per one electromagnetic field mode. Equivalently, $n_b$ can be interpreted as the noise strength per dimension. This occurs for example for time-bin or angular momentum encodings, where the broadband noise can be assumed to be flat over the temporal or the spatial detection window. In the case of time-frequency encoding, $n_b$ has the interpretation of the noise power spectral density expressed in the number of photons per unit time-frequency area. For the broadband noise model one can write
\begin{equation}\label{eq:w}
w = \frac{1 + {p_{\text{pair}}}/{4}}{1 + {p_{\text{pair}}}/{2} + {2 n_b d}/{\eta} + {n_b^2 d^2}/{(\eta^2 p_{\text{pair}})}}.
\end{equation}
Crucially, this means that it may not be optimal to increase the qudits dimension arbitrarily high as the potential gain from HDE in Eq.~(\ref{eq:key}) is countered by the increased noise. One should rather expect a tradeoff between these two effects with a maximum, beyond which increasing dimensionality actually worsens the QKD performance. 

In realistic applications the pair production probability is typically small, meaning that each received photon pair is a scarce resource. Under such restrictive conditions one should maximize the amount of secret key bits that can be extracted from a single pair which is quantified by the photon key efficiency (PKE)
\begin{equation}
{\mathrm{PKE}} = \frac{R_{\text{key}}}{\eta^2p_{\text{pair}}}.
\end{equation}
i.e. the ratio of the total key rate to the received signal rate. Using Eqs.~(\ref{eq:p_event}) and~(\ref{eq:key}) one obtains
\begin{align}\label{eq:PKE}
\mathrm{PKE} &= 
\left( 1 + \frac{p_{\text{pair}}}{2} + 2 d \frac{n_b}{\eta}  + \frac{n_b^2 d^2}{\eta^2p_{\text{pair}}} \right) 
\left[ \log_2 d - 2 H_d(Q) \right].
\end{align}

\section{Approximation}\label{sec:analytical}

In order to find the maximal PKE one needs to optimize Eq.~(\ref{eq:PKE}) over the parameters that can be in principle adjusted during the protocol, i.e.\ the qudit dimension $d$ and the pair production probability $p_{\text{pair}}$. The former depends on the particular HDE utilized in the QKD protocol, while the latter is the property of the entangled qudits source and typically can be changed in certain range by e.g. modifying the pump power. In general, the optimization can be done only numerically, however, in the regime of low noise parameter $\gamma=n_b/\eta\ll 1$ one can derive an analytical approximation for the optimal PKE. 

First of all, note that all the terms $p_\textrm{pair}, \gamma d, \gamma^2 d^2/p_{\textrm{pair}} \ll 1$. This means that after plugging $Q$ from Eqs.~\eqref{eq:Q} and \eqref{eq:w} into Eq.~(\ref{eq:PKE}) and expanding $H_d(Q)$ in the parameter $u=p_{\textrm{pair}}/4+2\gamma d+\gamma^2d^2/p_{\textrm{pair}}$ one can approximate PKE in the leading terms as
\begin{eqnarray}\label{eq:pke*}
    \textrm{PKE}&\approx& \left(1-2\gamma d-\frac{\gamma^2d^2}{p_{\textrm{pair}}}\right)\log_2 d +\\&+&2\left(\frac{p_{\textrm{pair}}}{4}+2\gamma d+\frac{\gamma^2d^2}{p_{\textrm{pair}}}\right)\\&\times&\left[\log_2\left(\frac{p_{\textrm{pair}}}{4}+2\gamma d+\frac{\gamma^2d^2}{p_{\textrm{pair}}}\right)-\log_2e\right].
\end{eqnarray}
The above expression reflects a trade-off between the information gain of high-dimensional encoding, quantified by $\log_2 d$, and the penalty caused by noise. For a fixed dimension $d$, in the vanishing noise limit, $\gamma \rightarrow 0$, the noise-dependent contribution vanishes and $\mathrm{PKE}^* \rightarrow \log_2 d$, the maximal possible amount of information that can be extracted per detected photon. On the other hand, for finite noise parameter values, the corresponding noise term, becomes increasingly significant with the growing dimension. As a consequence, the optimal PKE is a result of tradeoff relation between the above two effects.

By further assuming $\gamma d/p_{\textrm{pair}} \ll 1$ in Eq.~\eqref{eq:pke*} one can obtain the set of equations for the optimum
\begin{eqnarray}
   &\,& \frac{\partial\textrm{PKE}}{\partial p_{\textrm{pair}}} =\frac{2\gamma^2d^2}{p_{\textrm{pair}}^2}\ln\left(\frac{16d}{p_{\textrm{pair}}^2}\right)+\ln\left(\frac{p_{\textrm{pair}}}{4}\right)=0,\\
   &\,& \frac{\partial \textrm{PKE}}{\partial d}= 2\gamma d\ln\left(\frac{16d}{p_{\textrm{pair}}^2}\right)-1=0,
\end{eqnarray}
where in the second line we treated $d$ as a continuous parameter in anticipation that the optimal value $d \gg 1$. 
Neglecting higher order terms, the solution to the above set of equations is given by
\begin{eqnarray}\label{eq:d*}
    p_{\textrm{pair}}^{*}&=&\left\{-\ln\left(\frac{16}{\gamma}\right)W_{-1}\left[-\frac{1}{16\ln\left(\frac{16}{\gamma}\right)}\right]\right\}^{-1/2},\\ d^{*}&=&\frac{1}{2\gamma\ln\left(\frac{16}{\gamma}\right)}.
\end{eqnarray}
where $W_{-1}$ denotes the $-1$ branch of the Lambert function. Note that in the low-noise regime $d^*\sim 1/|2\gamma\ln\gamma|\to\infty$, i.e. in the idealized scenario characterized by the absence of noise it is always optimal to use maximal available qudit dimension. Importantly, the optimal pair production probability for the optimal qudit dimension is finite and nonzero whenever the noise parameter does not vanish $\gamma>0$. In particular, for low noise it scales logarithmically $p_{\textrm{pair}}^*\sim 1/|\ln\gamma|^{1/2}$, indicating that the optimum is rather flat and that it approaches $0$ only in the absence of noise. It is therefore enough to take pair production probability only in the rough vicinity of the true maximum. Using the above results, the approximate expression for PKE in Eq.~\ref{eq:pke*} is given by
\begin{eqnarray}\label{eq:pke_sim}
    \text{PKE}^*&=&\log_2\left[\frac{1}{2\gamma e\ln\left(\frac{16}{\gamma}\right)}\right]+\\&-&\frac{\log_2e}{2}\left\{\sqrt{-\frac{W_{-1}\left[-\frac{1}{\ln\left(\frac{16}{\gamma}\right)}\right]}{\ln\left(\frac{16}{\gamma}\right)}}+\right.\\&+&\left.\frac{1}{\sqrt{-\ln\left(\frac{16}{\gamma}\right)W_{-1}\left[-\frac{1}{\ln\left(\frac{16}{\gamma}\right)}\right]}}\right\}.
\end{eqnarray}
The above expression can be further approximated up to the first order as
\begin{equation}\label{eq:PKE_lax}
    \textrm{PKE}^*\approx -\log_2(2e\gamma)-\log_2\left[\ln\left(\frac{1}{\gamma} \right)\right].
\end{equation}
Interestingly, note that for $\gamma\to 0$, i.e. vanishing noise, the efficiency diverges \cite{Kochman2014}, which is a similar situation as in classical communication \cite{GuhaPRL2011, Jarzyna2017, Ding2017}. The doubly logarithmic term, although being in principle higher order, cannot be discarded, as it is actually comparable to the leading order term for vast region of parameter $\gamma$ values, including most realistic scenarios.

\section{Optimized PKE}\label{sec:results}

\begin{figure*}[t!]
  \includegraphics[width=1\textwidth]{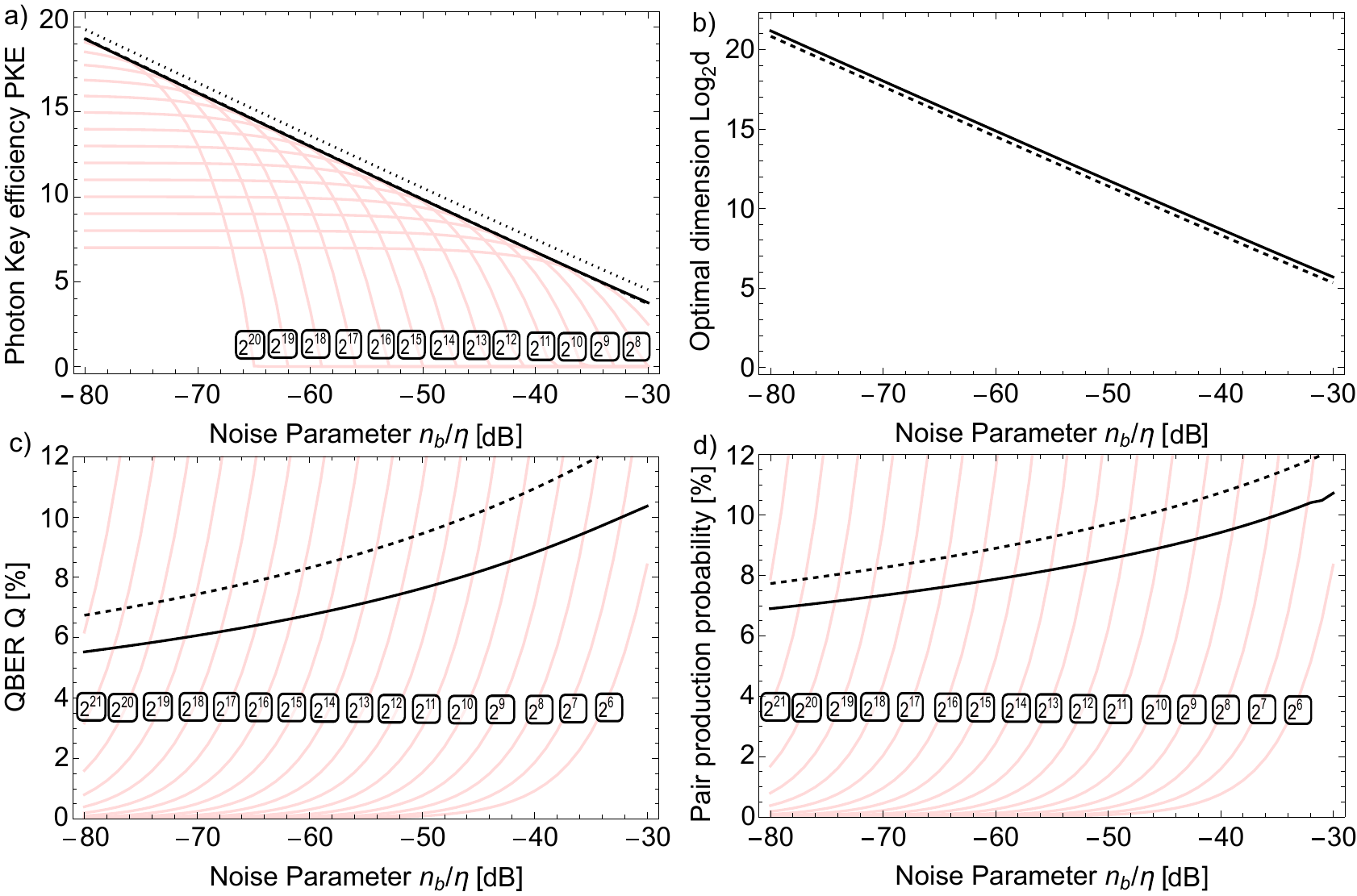}
    \caption{(a) Optimal photon key efficiency and the corresponding encoding qudit dimension $d$ (a) as a function of noise parameter. The approximation of PKE, Eq.~(\ref{eq:pke_sim}), represented by the black dashed line is indistinguishable from the exact curve while the result in Eq.~(\ref{eq:PKE_lax}), indicated by the black dotted line, gives a slightly weaker approximation. The light red lines represent optimized PKE for a given value of qudit dimension. (b) Optimal qudit dimension, thin dashed line shows approximate analytical result Eq.~(\ref{eq:d*}). (c) The corresponding quantum bit error rate (QBER) and (d) the optimal pair-production probability as a function of noise parameter. The light red lines represent optimized QBER and $p_{\textrm{pair}}$, respectively, for a given value of qudit dimension and the black dashed lines represent respective the analytical approximations based on Eq.~\eqref{eq:d*}.}\label{fig:results}
\end{figure*}

 The exact numerical optimization of PKE with respect to encoding dimension $d$  and the pair production probability $p_{\text{pair}}$ is shown in Fig.~\ref{fig:results}(a). It is seen that in agreement with Eq.~(\ref{eq:pke_sim}), the optimal photon key efficiency decreases with increasing noise, while in the low-noise regime it approaches infinity. The corresponding optimal qudit dimension, seen in Fig.~\ref{fig:results}(b), increases as the noise parameter decreases, indicating that higher-dimensional encoding becomes increasingly advantageous in the weak noise regime. On the other hand, when the noise becomes substantial, the optimal dimension approaches $d^*=2$, meaning that standard qubit-based encoding is preferable. The analytical approximations for the optimal photon key efficiency $\text{PKE}^{*}$ and the corresponding qudit dimension $d^{*}$, given by Eq.~(\ref{eq:pke*}) and Eq.~(\ref{eq:d*}) respectively, are shown by the dashed lines in Figs.~\ref{fig:results}(a), (b). It is seen that the approximate expressions accurately reproduce the numerical results in the considered noise range. Interestingly, the optimal PKE attainable for a given qudit dimension saturates for small values of noise parameter, indicating that one does not need to increase the dimension indefinitely if attaining a certain level of PKE is enough.

Figure~\ref{fig:results}(c) presents the corresponding QBER. It is seen that it increases monotonically with the noise parameter, as expected. The optimal pair-production probability, seen in Fig.~\ref{fig:results}(d), decreases with decreasing noise and very slowly tends to zero as $\gamma \rightarrow 0$, consistently with the asymptotic behavior obtained in Eq.~(\ref{eq:d*}). However, for a fixed $\gamma >0$, the optimal $p_{\textrm{pair}}$ is non-zero. Surprisingly, this is a different behavior than the one observed in classical communication, where it is always optimal to take vanishing signal strength irrespectively of the noise strength \cite{Verdu1990,Jarzyna2017,Ding2017}. The reason is the fundamentally different role of background noise in QKD, whose performance is crucially susceptible to noise-induced disturbances assumed to be induced by the eavesdropper. Note also, that if one fixes the qudit dimension, both optimal pair production probability and QBER change behavior dramatically and quickly tend to $0$ with decreasing noise parameter.

\section{Conclusions}\label{sec:conclusions}

In the photon-starved regime, natural for the space optical links, performance is highly limited by the very weak signal strength and the received background noise. Since every registered photon is a crucial resource in such demanding conditions, one aims at optimizing the amount of secret key that can be extracted per single received entangled pair. High-dimensional QKD is therefore necessary as it allows to increase the amount of secret bits carried by a single photon. We derived the optimal secret key efficiency for a high dimensional generalization of the BBM92 protocol and showed that in the presence of additive noise it is upper bounded by an expression depending solely on the noise-to-transmittance ratio. In the absence of noise, high-dimensional encoding allows, in principle, a diverging secret-key efficiency, emphasizing the benefits of increased dimensionality in the low noise regime.
On a more general note, the parallel between the roles of the photon information efficiency in data transmission (classical communication) and the photon key efficiency in secret key distribution (quantum communication) can be viewed as yet another signature of profound analogies that exist between the worlds of classical and quantum optics \cite{QianOPTICA2015,EberlyPhyScr2016}.

\begin{acknowledgements}
This work was supported in part by the European Union’s Horizon Europe research and innovation programme under the project ‘Quantum Security Networks Partnership’ (QSNP, Grant Agreement No. 101114043).
The ``Quantum Optical Technologies''
(FENG.02.01-IP.05-0017/23) project is carried out within the Measure 2.1 International Research Agendas programme of the Foundation for Polish Science, co-financed by the European Union under the European Funds for Smart Economy 2021-2027 (FENG).
\end{acknowledgements}

\bibliography{High}

\end{document}